\documentclass[10pt,a4paper,twocolumn]{article}
\usepackage[margin=18mm,top=19mm,bottom=21mm,columnsep=6mm,footskip=11mm]{geometry}
\usepackage[T1]{fontenc}
\usepackage{amsmath,stix2,graphicx,microtype}
\usepackage[numbers,sort&compress]{natbib}
\usepackage[font=small,labelfont=bf,labelsep=period]{caption}
\usepackage{titlesec}
\usepackage[hidelinks]{hyperref}
\hypersetup{pdftitle={A Versatile Metasurface Vision Processor for Efficient Perception},pdfauthor={Danlin Xu, Yuchen Ma, Haoyu Yue, Wenyang Hu, Guangzhou Geng, Baogang Quan, Yunhui Gao, Liangcai Cao}}
\newcommand{\email}[1]{\href{mailto:#1}{#1}}
\titleformat{\section}{\large\bfseries}{\thesection}{.65em}{}
\titleformat{\subsection}{\normalsize\bfseries}{\thesubsection}{.65em}{}
\titlespacing*{\section}{0pt}{13pt plus 3pt minus 2pt}{6pt}
\titlespacing*{\subsection}{0pt}{10pt plus 2pt minus 2pt}{5pt}
\title{A Versatile Metasurface Vision Processor\\for Efficient Perception}
\author{Danlin Xu\textsuperscript{1}, Yuchen Ma\textsuperscript{1}, Haoyu Yue\textsuperscript{1}, Wenyang Hu\textsuperscript{1},\\[2pt]
Guangzhou Geng\textsuperscript{2}, Baogang Quan\textsuperscript{2}, Yunhui Gao\textsuperscript{1,*}, and Liangcai Cao\textsuperscript{1,*}}
\date{}
\makeatletter
\renewcommand{\maketitle}{%
  \begingroup
  \centering
  {\fontsize{20}{23}\selectfont\bfseries\@title\par}
  \vspace{10pt}
  {\large\@author\par}
  \vspace{7pt}
  {\small
   \textsuperscript{1}State Key Laboratory of Precision Measurement Technology and Instruments, Department of Precision Instrument, Tsinghua~University, Beijing, 100084, China\par
   \textsuperscript{2}Beijing National Laboratory for Condensed Matter Physics, Institute of Physics, Chinese Academy of Sciences, Beijing, 100190, China\par
   \vspace{4pt}
   \textsuperscript{*}Correspondence: Yunhui Gao (\email{yunhuigao@tsinghua.edu.cn}) ~|~ Liangcai Cao (\email{clc@tsinghua.edu.cn})\par}
  \endgroup}
\makeatother

\begin{document}
\twocolumn[{%
\maketitle
\vspace{12pt}
\hrule
\vspace{8pt}
\noindent\textbf{Abstract}\quad
Visual perception for edge intelligence requires fast, energy-efficient processing, yet electronic feature extraction consumes substantial computational resources. Optical front-end processing can offload this computation from downstream digital processors, but many existing implementations rely on task-specific optimization or bulky optical components, which limit versatility and system integration. Here, a versatile metasurface vision processor (VMVP) is proposed for parallel optical convolution using a single ultracompact dielectric metasurface. VMVP integrates nine predesigned multichannel kernels encoded with vortex phases and directional phase steps into the metasurface through spatial multiplexing. The metasurface enables single-shot extraction of edge, contour, and orientation features before photodetection, serving as a task-agnostic feature extractor without requiring redesign for diverse vision tasks. With a lightweight, programmable digital backend, VMVP enables high-accuracy target classification and video action recognition, together with noise-robust imaging. By offloading feature extraction to the metasurface, VMVP reduces inference latency and energy consumption on a central processing unit (CPU) by more than $1{,}200\times$ relative to fully electronic implementations of the same pipelines. This work highlights the potential of meta-optical devices for high-performance visual processing in autonomous driving, wearable devices, and robotics.
\par\smallskip
{\small\noindent\textbf{Keywords}\quad Metasurface, Photonic computing, Optical feature extraction, Spatial multiplexing, Machine vision\par}
\vspace{8pt}
\hrule
\vspace{6pt}
}]

\section{Introduction}

Vision plays an important role in human perception and interaction with the world~\mbox{\cite{1}}. In recent years, advanced vision processors have been developed to support edge intelligence in autonomous vehicles~\mbox{\cite{2}}, wearable devices~\mbox{\cite{3}}, and robotic systems~\mbox{\cite{4}}. By leveraging multilayer neural networks to extract hierarchical representations from data, deep learning has achieved remarkable performance in visual processing~\mbox{\cite{5}}. As performance requirements increase, the growing complexity of deep neural networks results in substantial computational costs and energy consumption~\mbox{\cite{6}}. Due to the von Neumann bottleneck, conventional electronic computing architectures struggle to support real-time visual inference on edge devices~\mbox{\cite{69,70,72}}. Extracting visual features before photodetection can reduce the computational burden on electronic processors~\mbox{\cite{75}}. Photonic computing has emerged as a promising avenue for pre-sensor processing, as optical systems offer significant advantages over electronic processors in computing speed, energy efficiency, parallelism, and bandwidth~\mbox{\cite{10,11,31,33,62,63}}. In particular, free-space platforms implement large-scale linear operations with light propagation through passive optical elements, enabling sub-picosecond processing latency with negligible power consumption~\mbox{\cite{12,13,14,67}}. Nevertheless, all-optical computing architectures can struggle to exceed the inference performance of electronic computing systems because of limited nonlinear processing capabilities and sensitivity to system perturbations~\mbox{\cite{15,16,23,34}}.

Hybrid optoelectronic architectures that integrate an optical encoder with a digital decoder have attracted increasing attention for their potential to improve computational performance~\mbox{\cite{17,19,20,22,25}}. Specifically, vector-matrix multiplications in convolution layers, which dominate the computational cost of convolutional neural networks (CNNs), are offloaded to the optical front end, while nonlinear processing is handled by the digital backend~\mbox{\cite{61}}. Such optical convolution has been implemented with $4f$ optical correlators~\mbox{\cite{26,27}}, spatial light modulators~\mbox{\cite{29}}, and optical masks~\mbox{\cite{21,28}}. Metasurfaces, planar optical devices comprising engineered arrays of subwavelength nanostructures, offer a promising route to reducing the hardware footprint and scaling up optical computation~\mbox{\cite{32,76,77}}. Through tailored nanostructure geometries and arrangements, metasurfaces enable precise control over multiple optical degrees of freedom, including amplitude, phase, and polarization~\mbox{\cite{44,73,74}}. Such versatile control facilitates the implementation of spatial differentiation~\mbox{\cite{64}} and convolution~\mbox{\cite{35,36,37,38}}, making metasurfaces particularly attractive for optical front-end processing. In cascaded metasurface architectures, using separate layers for imaging and kernel encoding requires precise interlayer alignment and spacing control~\mbox{\cite{35,36}}. In single-metasurface designs, encoding signed kernels in separate positive and negative channels requires careful channel matching and electronic subtraction of the corresponding outputs~\mbox{\cite{37,38}}. Furthermore, task-specific convolutional kernel optimization can limit the versatility of optical encoders. An optical convolution scheme for general-purpose vision processing has been developed~\mbox{\cite{39}}. However, different features are acquired by multiple camera modules with different metasurface-to-sensor spacings, resulting in additional calibration requirements. Achieving single-shot, parallel feature extraction for diverse vision tasks using a single passive metasurface remains a challenge.

Here, we propose a versatile metasurface vision processor (VMVP) that uses a single, ultracompact, passive metasurface for target classification, video action recognition, and noise-robust imaging. VMVP combines a task-agnostic optical convolution front end for feature extraction with a programmable digital backend for visual inference. The metasurface, comprising 3.69 million silicon nanopillars, spatially multiplexes nine predesigned convolution kernels encoded with vortex phases and directional phase steps, enabling parallel extraction of explicit edge, contour, and orientation features in a single shot. The resulting multichannel feature maps are processed by a lightweight digital neural network, enabling adaptation to diverse vision applications without redesigning the metasurface. By offloading computationally intensive digital convolutions to optical processing, VMVP enables efficient visual perception. We demonstrate accuracies of 97.1\% for handwritten digit classification, 86.25\% for fashion item classification, and 94.5\% for video-based action recognition, as well as high-fidelity imaging under input noise perturbations. Compared with task-optimized optical convolution methods, VMVP reduces training time and energy consumption per epoch by more than an order of magnitude. Experiments demonstrate efficient image and video processing with VMVP, with both inference latency and energy consumption on a central processing unit (CPU) reduced by more than $1{,}200$-fold relative to fully electronic implementations of the same pipelines. The estimated computing speed and energy efficiency reach 20.69 tera-operations per second (TOPS) and 4.32 tera-operations per second per watt (TOPS/W), respectively, outperforming representative optoelectronic architectures (Supplementary Table 1). VMVP thus highlights the potential of meta-optical devices for high-performance visual processing in edge intelligence and autonomous perception.

\section{Results}

\subsection{The architecture of VMVP}

\begin{figure*}[tp]
\centering
\includegraphics[width=\textwidth]{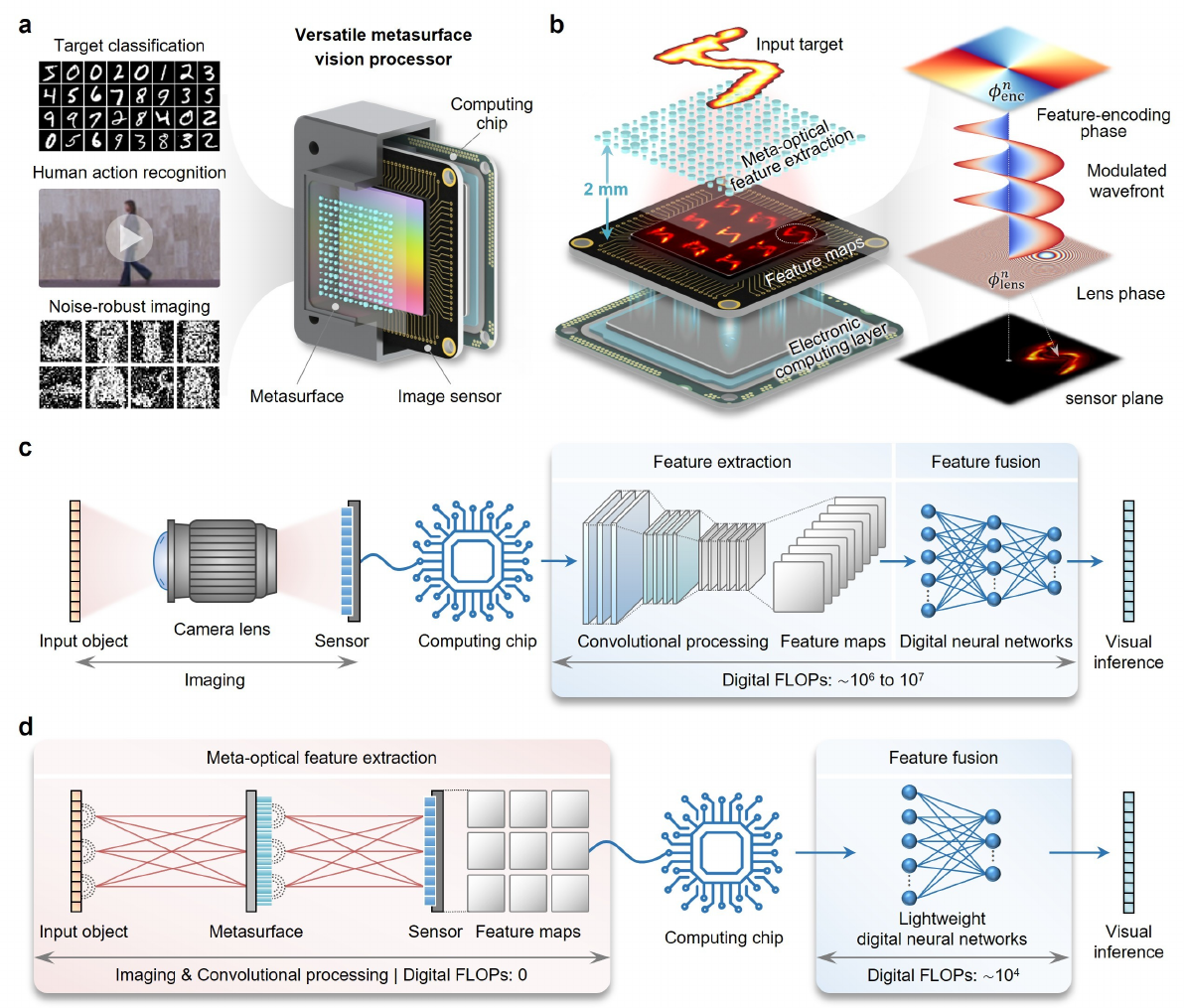}
\caption{\textbf{Overview of the proposed VMVP architecture.} \textbf{a}, Schematic illustration of VMVP, which comprises a single metasurface, a CMOS image sensor, and a computing chip for applications including target classification, human action recognition, and noise-robust imaging. \textbf{b}, Working principle of VMVP, combining meta-optical feature extraction and electronic computing. The metasurface generates multiple feature maps by modulating the incident optical field with designed feature-encoding phase and lens phase profiles. \textbf{c}, Workflow of electronic computing based on CNNs for vision tasks. \textbf{d}, Workflow of the optoelectronic computing architecture VMVP for vision tasks.}
\label{fig1}
\end{figure*}

Figure~\ref{fig1}a illustrates the architecture of VMVP, a vision processor that extracts visual features in the optical domain before photodetection. VMVP comprises a single metasurface, an image sensor, and a computing chip, supporting applications in target classification, video-based human action recognition, and noise-robust imaging. The working principle of VMVP is shown in Figure~\ref{fig1}b. The metasurface serves as the optical front end, spatially multiplexing diverse feature-encoding phase profiles to extract edge, contour, and orientation features in parallel (Supplementary Video 1). The image sensor captures the intensity of the resulting multichannel feature maps in a single shot, and the digital backend processes them for visual inference (as detailed in the Methods and Supplementary Note 1). The metasurface provides a compact optical front end with the potential for direct integration with a commercial image sensor at a separation of 2~mm. In a representative channel, a vortex phase profile that produces a helical wavefront carrying orbital angular momentum (OAM)~\mbox{\cite{68}} modulates the optical field of the digit `5’, while an off-axis metalens phase directs the modulated field to a predefined region of the sensor. For $N$ spatially multiplexed channels, the feature extraction process in VMVP can be formulated as an optical convolution
\begin{equation}
I_o(x_o,y_o)=\mathcal{S}\left [ C\left |\sum_{n=1}^{N} [U_i\ast w_n ](x_o-\Delta x_n,y_o-\Delta y_n) \right |^2 \right ],
\label{eq1}
\end{equation}
where $(x_o,y_o)$ denotes the transverse position in the sensor plane. $U_i$ denotes the effective input field, which incorporates image inversion and a quadratic phase factor. The effective coherent point spread function (PSF) $w_n$ is obtained by Fourier transforming the $n$th channel's complex pupil function, which incorporates the feature-encoding phase. The offset $(\Delta x_n,\Delta y_n)$ specifies the lateral displacement of the $n$th channel relative to the optical axis. $C$ is a constant intensity scaling factor. $\mathcal{S}$ represents pixel integration and spatial sampling by the sensor. The derivation of the optical convolution model is provided in Supplementary Note 2. 

As shown in Figure~\ref{fig1}c, conventional vision processing uses a camera lens to form an image of the scene, digitizes the full image at the sensor, and runs a CNN on an electronic computing chip for inference. Such digital CNNs involve feature extraction and feature fusion, typically comprising $10^{6}$ to $10^{7}$ digital floating-point operations (FLOPs)~\mbox{\cite{46}}. Convolutional layers dominate the computational cost during inference, owing to the large number of multiply-accumulate operations and the associated memory-access overhead. For spatial-domain convolution of an $L \times L$ feature map with an $r \times r$ kernel, the computational complexity scales as $O(L^{2}r^{2})$ in the spatial domain, where $L$ and $r$ denote the respective side lengths of the feature map and convolution kernel in pixels. This computational cost can increase inference latency and energy consumption~\mbox{\cite{27}}.

Electronic feature extraction is offloaded from electronic processors to optical hardware to alleviate the computational burden, as shown in Figure~\ref{fig1}d. Unlike existing paradigms based on doublet metasurfaces~\mbox{\cite{41}}, cascaded metasurfaces~\mbox{\cite{35,36}}, and dual feature-extraction modules~\mbox{\cite{39}} for optical feature extraction, VMVP uses a single metasurface with 3.69 million meta-atoms to perform parallel convolutional processing of input targets before photodetection. The metasurface spatially multiplexes predesigned complex-amplitude kernels to extract explicit structural features and enables single-shot acquisition of nine-channel feature maps. Across different channels, vortex phases with distinct topological charges are introduced to act analogously to spatial differential operators, enabling the extraction of object edges and contours~\mbox{\cite{29,42,43}}. Phase-step modulations are further incorporated to generate directional phase discontinuities, producing orientation-selective responses analogous to directional filtering in CNNs~\mbox{\cite{45}}. To achieve versatility in visual processing, the optical front end adopts a task-agnostic feature extractor, while a lightweight, programmable digital backend with $10^4$ FLOPs performs feature fusion and downstream inference for diverse vision applications. Through hardware-level convolutional processing, VMVP offloads feature extraction from the electronic processor and improves overall system efficiency. 

\subsection{Metasurface design and characterization}

\begin{figure*}[tp]
\centering
\includegraphics[width=0.94\textwidth]{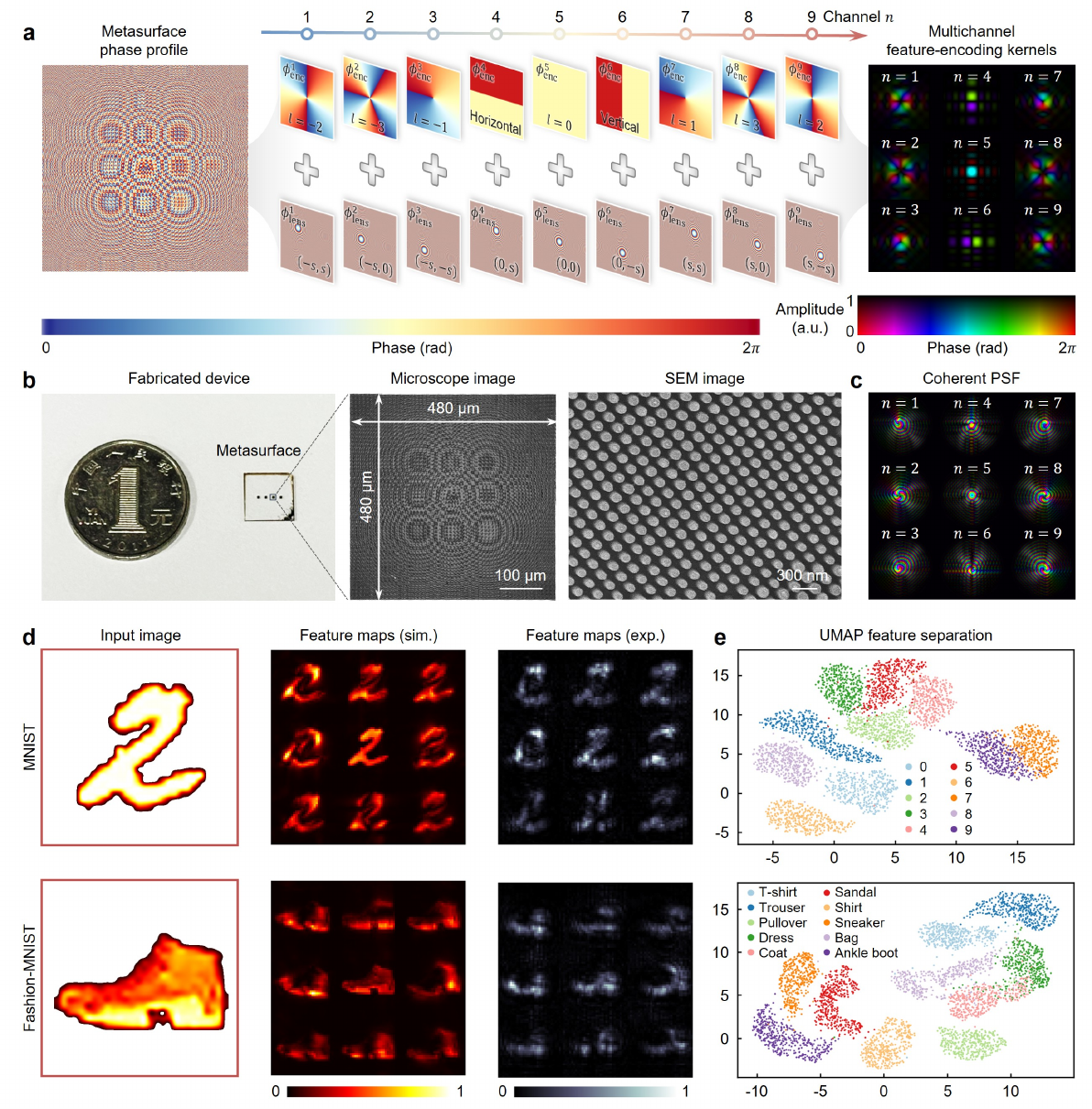}
\caption{\textbf{Metasurface design and experimental characterization.} \textbf{a}, Design principle of the metasurface phase profile and multichannel feature-encoding kernels. Each feature-encoding phase profile is combined with a corresponding metalens phase profile to focus the encoded features onto a distinct spatial region. \textbf{b}, Photograph of the fabricated metasurface chip before mounting, bright-field optical micrograph and scanning electron microscopy (SEM) image. The solid blue outline indicates the metasurface used for optical feature extraction in the experiments. \textbf{c}, Coherent PSF map, with channel indices indicated above the corresponding images. \textbf{d}, Representative input targets from the MNIST and Fashion-MNIST datasets and their corresponding simulated and experimentally measured feature maps. \textbf{e}, Uniform Manifold Approximation and Projection (UMAP) visualization of the experimentally measured feature maps obtained from $4{,}000$ images in each of the MNIST and Fashion-MNIST datasets, revealing distinct clustering and separation of the 10 classes.}\label{fig2}
\end{figure*}

The design principle of the metasurface phase profile is illustrated in Figure~\ref{fig2}a. For the purpose of enabling single-shot acquisition of multichannel feature maps, the metasurface phase profile is constructed by superimposing multiple feature-encoding phases with their corresponding metalens phases, as given by
\begin{equation}
\Phi_{\textrm{meta}}(x,y)
=
\arg\left\{
\sum_{n=1}^{N}
\exp\left[
\mathrm{j}\left(
\phi_{\textrm{lens}}^{n}(x,y)
+
\phi_{\textrm{enc}}^{n}(x,y)
\right)
\right]
\right\},
\label{eq2}
\end{equation}
where $\arg$ extracts the phase component of the complex field. $\phi _{\textrm{enc}}^{n}$ represents the feature-encoding phase of the $n$th channel, and $\phi _{\textrm{lens}}^{n}$ denotes the metalens phase for spatial separation. 

Spatial multiplexing is achieved by introducing multichannel metalens phases with distinct lateral focal offsets~\mbox{\cite{36,47}}, which direct the feature maps to spatially separated sensor regions for parallel readout. The hyperbolic phase profile of the $n$th metalens channel can be described as 
\begin{equation}
\phi _{\textrm{lens}}^{n}(x,y)=\frac{2\pi}{\lambda }\left ( f-\sqrt{f^{2}+(x-\varepsilon _{n})^2+(y-\eta_{n})^2}  \right ),  
\label{eq3}
\end{equation}
where $\lambda$ is the wavelength. $f$ denotes the focal length. $x$ and $y$ represent the spatial coordinates on the metasurface plane. $(\varepsilon_n,\eta_n)$ denotes the lateral offset of the $n$th focal spot in the design focal plane. The corresponding displacement of the $n$th channel on the sensor plane is $(\Delta x_n,\Delta y_n)=\frac{d}{f}(\varepsilon_n,\eta_n)$. $d$ is the metasurface-to-sensor distance.
 
Task-agnostic optical feature extraction is enabled by the feature-encoding phase $\phi _{\textrm{enc}}$, which comprises directional $\pi$-phase-step patterns~\mbox{\cite{45}} and vortex phases with different topological charges~\mbox{\cite{65,66}}
\begin{equation}
\phi_{\textrm{enc}}^{n}(x,y) =
\begin{cases}
\begin{aligned}
&\frac{\pi}{2}\left[1-\textrm{sgn}(y)\right], && n=4\\
&\frac{\pi}{2}\left[1-\textrm{sgn}(x)\right], && n=6\\
&l_n\operatorname{atan2}\left(y,x\right), && n \in\{1,2,3,5,7,8,9\},
\end{aligned}
\end{cases}
\label{eq4}
\end{equation}
where $\textrm{sgn}$ is the sign function. $\operatorname{atan2}(y,x)$ gives the azimuthal angle. The fourth and sixth channels encode horizontal and vertical $\pi$-phase-step profiles, respectively, each comprising two half-planes with a relative phase difference of $\pi$. The remaining channels implement vortex phases with topological charges $l$ equal to $0, \pm1, \pm2, \pm3$, where $\pm$ indicates the chirality of the vortex. The feature responses of different channels are provided in Supplementary Notes 3 and 4. As shown in the multichannel feature-encoding kernel profiles, $l=0$ provides a reference response for global morphology and internal intensity distributions. For the vortex-encoded channels, the absolute topological charges $|l|=1,2,3$ introduce first-, second-, and third-order angular weights, respectively, producing distinct complex-amplitude convolution kernels. The first-order channels emphasize edge transitions and overall contours, the second-order channels highlight the spatial structure of inner boundary transition bands, and the third-order channels yield high-contrast contours through stronger suppression of interior responses. For a given $|l|$, channels with opposite topological charges exhibit distinct local boundary contrast (Supplementary Note 5). The horizontal and vertical phase-step channels employ directional kernels with a Hilbert-transform representation to preferentially enhance horizontal and vertical boundaries, respectively. The channels thus provide complementary spatial representations of the object, with the full nine-channel configuration yielding the highest classification accuracy in the ablation study (Supplementary Note 6). 

The metasurface consists of cylindrical silicon nanopillars periodically arranged on a silicon dioxide substrate. The photograph of the fabricated device, the bright-field optical microscopy image, and the scanning electron microscopy (SEM) image are exhibited in Figure~\ref{fig2}b. The rotational symmetry of the nanopillars provides polarization-insensitive phase modulation under normal incidence. By varying the nanopillar radius from 60 to 86~nm while maintaining a constant height of 600 nm and a lattice period of 250 nm, the meta-atoms provide full 0–2$\pi$ phase coverage with transmission exceeding 85\% at the operating wavelength of 680 nm. The local nanopillar geometry is selected according to the prescribed phase profile, enabling multichannel focusing and feature encoding within a single patterned layer. The metasurface integrates $1920 \times 1920$ meta-atoms within overall device dimensions of 480~$\mu\textrm{m}$ $\times$ 480~$\mu\textrm{m}$. Further details of the unit-cell design and fabrication are provided in Supplementary Note 7 and the Methods section. The compact device footprint and planar architecture facilitate integration with image sensors, paving the way for intelligent edge-vision systems. The multichannel effective coherent PSF is shown in Figure~\ref{fig2}c. The experimental setup used to evaluate the performance of the metasurface is described in Supplementary Notes 8 and 9. The measured focal intensity distributions agree with simulations across the nine channels (Supplementary Note 10).

We conducted experiments on various visual processing tasks to validate the performance of VMVP. Representative input targets with their corresponding simulated and experimentally measured feature maps for the MNIST (Modified National Institute of Standards and Technology) and Fashion-MNIST datasets~\mbox{\cite{49}} are presented in Figure~\ref{fig2}d. The experimental measurements are in close agreement with theoretical calculations, confirming the high fidelity of the optical feature extraction process. Through spatial multiplexing, the input target can be encoded by nine specifically engineered phase profiles and projected onto distinct regions of the sensor plane, producing spatially separated feature maps. As observed, each channel extracts distinct visual features in parallel during light propagation through the metasurface, including edges, contours, and orientations of the object. 

To analyze the discriminative capability of optical feature representations, experimentally measured feature maps are projected into a two-dimensional latent space via Uniform Manifold Approximation and Projection (UMAP)~\mbox{\cite{50}}. As shown in Figure~\ref{fig2}e, the UMAP visualization of $4{,}000$ samples from each of the MNIST and Fashion-MNIST datasets exhibits compact intra-class clustering and clear inter-class separability across all ten categories. Such feature separability confirms that the optical front end performs effective feature extraction for digital inference, rather than generating arbitrary spatial projections.

\subsection{Target classification with VMVP}

\begin{figure*}[tp]
\centering
\includegraphics[width=0.93\textwidth]{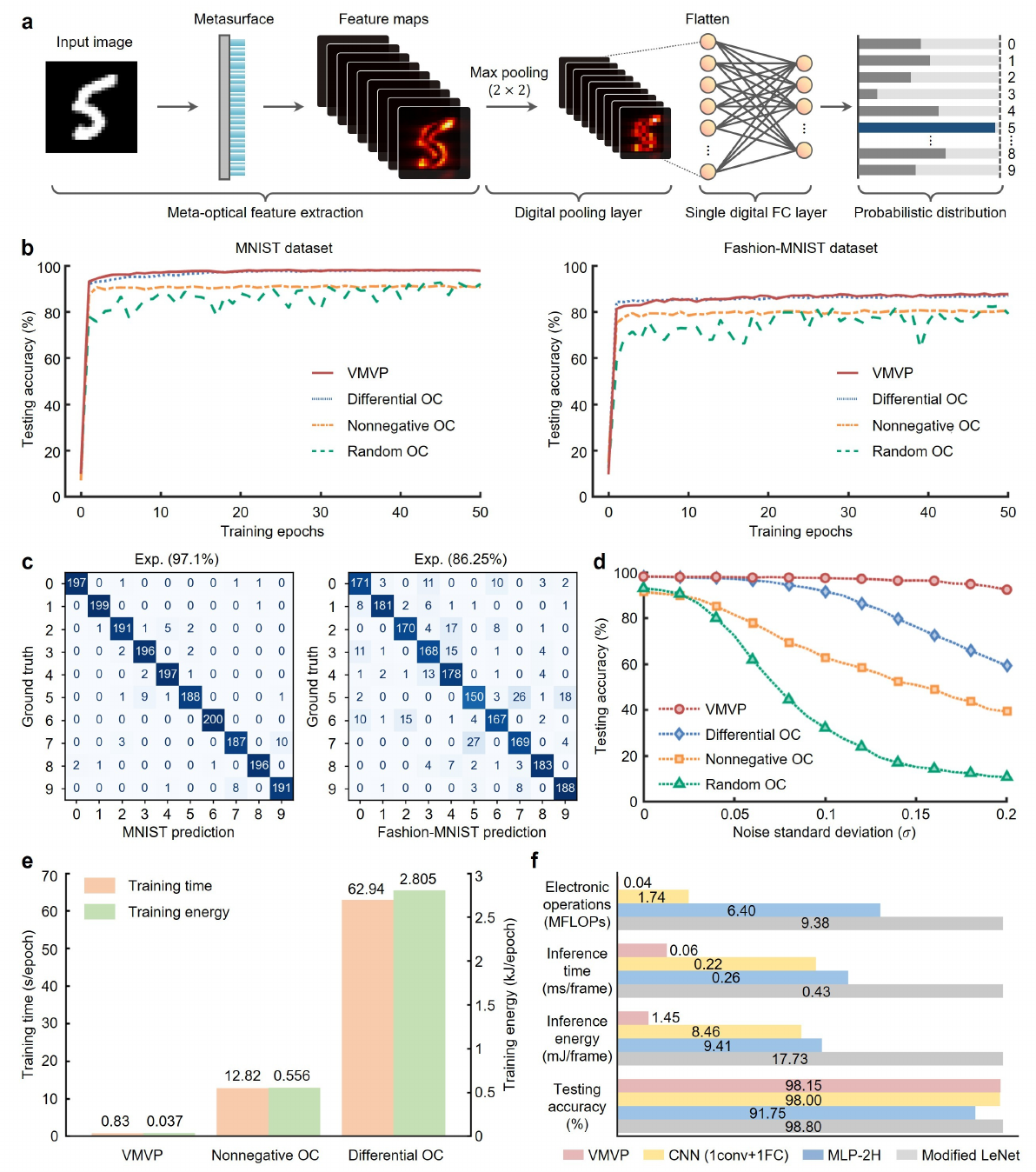}
\caption{\textbf{Target classification performance of VMVP.} \textbf{a}, Schematic of the VMVP-based target classification framework. \textbf{b}, Classification accuracy on $2{,}000$ test images from each of the MNIST and Fashion-MNIST datasets as a function of training epoch for VMVP, differential optical convolution (OC), nonnegative OC and random OC. \textbf{c}, Experimentally measured confusion matrices for VMVP-based classification of MNIST and Fashion-MNIST images. For Fashion-MNIST, labels 0–9 correspond to T-shirt/top, trouser, pullover, dress, coat, sandal, shirt, sneaker, bag and ankle boot, respectively. \textbf{d}, Classification accuracy of VMVP and the other OC methods on $2{,}000$ MNIST test images as a function of the noise standard deviation $\sigma$. \textbf{e}, Training time and training energy consumption of VMVP, differential OC, and nonnegative OC. \textbf{f}, Comparison of VMVP, a convolutional neural network comprising one convolutional layer and one fully connected layer (CNN, 1conv+1FC), a multilayer perceptron with two hidden layers (MLP-2H) and a modified LeNet in terms of electronic operations, inference time, inference energy consumption and MNIST classification accuracy.}
\label{fig3} 
\end{figure*}

The designed VMVP is demonstrated for target classification tasks using the MNIST and Fashion-MNIST datasets. A typical workflow of the VMVP-based target classification framework is illustrated in Figure~\ref{fig3}a. Light modulated by the input target passes through the metasurface, where parallel meta-optical feature extraction enables the simultaneous generation of nine-channel feature maps in a single shot. After optical convolution, these measured feature maps are subsequently sent into a small-scale digital neural network to further enhance classification performance. The lightweight electronic backend comprises a $2 \times 2$ max-pooling layer and a fully connected (FC) layer for feature aggregation and final classification, with approximately 17.6K digital parameters. For performance evaluation, $2{,}000$ samples spanning 10 classes from each of the MNIST and Fashion-MNIST datasets are used to assess the classification capability of VMVP (Supplementary Video 2). 

To evaluate the effectiveness of the optical convolution implemented in VMVP, we compare VMVP with different optical convolution schemes while keeping the rest of the architecture unchanged. Differential optical convolution uses trainable phase masks to generate a pair of nonnegative intensity PSFs and electronically subtracts the corresponding convolution outputs to realize a signed convolutional kernel~\mbox{\cite{37,38}}. Nonnegative optical convolution replicates the input across channels, applies learned nonnegative weights to each copy, and integrates the weighted intensities over local regions~\mbox{\cite{36}}. Random optical convolution uses fixed and randomly sampled kernels, with training confined to the electronic classifier. Figure~\ref{fig3}b shows the test accuracy as a function of training epoch for each method on the MNIST and Fashion-MNIST datasets. For MNIST classification, nonnegative and random optical convolution achieve accuracies of 91.4\% and 93.05\%, respectively. Using task-agnostic meta-optical feature extraction, VMVP achieves a simulated classification accuracy of 98.15\%, comparable to that of differential optical convolution, without requiring task-specific phase-mask optimization. A similar trend is observed on the more challenging Fashion-MNIST dataset. Nonnegative and random optical convolution attain classification accuracies of 80.75\% and 82.65\%, respectively. In contrast, VMVP achieves a simulated accuracy of 87.85\%, comparable to that of differential optical convolution. The confusion matrices are presented in Figure~\ref{fig3}c, demonstrating experimental classification accuracies of $97.1\%$ for the MNIST dataset and $86.25\%$ for the Fashion-MNIST dataset. These demonstrations highlight the effectiveness of meta-optical feature extraction for high-accuracy target classification.

In practical vision tasks, incident optical signals are inevitably affected by noise. To evaluate noise robustness, we added white Gaussian noise with standard deviation $\sigma$ to $2{,}000$ MNIST test images. Figure~\ref{fig3}d shows the resulting classification accuracy as a function of $\sigma$. All optical convolution models were trained on noise-free images and evaluated on identical test inputs at each noise level. VMVP maintained a classification accuracy of at least 92.45\% across the tested range $0 \leq \sigma \leq 0.2$. By contrast, the differential, nonnegative, and random methods exhibit a pronounced decline in accuracy as $\sigma$ increases, with each falling below 59.25\% at $\sigma=0.2$. Further, VMVP shows greater noise tolerance than a reference without feature-encoding phase modulation (Supplementary Note 11). VMVP trained on noise-free images achieves accuracy comparable to that of a noise-augmented CNN on noisy images (Supplementary Note 12). The multichannel feature-encoding kernels generate robust feature representations, which help preserve class-discriminative information under input noise (Supplementary Note 13). 

To assess training efficiency, we compare the training time and energy consumption of VMVP with those of two task-optimized optical convolution methods on the CPU, as shown in Figure~\ref{fig3}e. VMVP requires 0.83 s and 0.037 kJ per epoch, compared with 12.82 s and 0.556 kJ for nonnegative optical convolution and 62.94~s and 2.805~kJ for differential optical convolution. VMVP reduced both per-epoch training time and energy consumption by more than an order of magnitude, with reduction factors of approximately 15 relative to the nonnegative method and 76 relative to the differential method. The fixed, task-agnostic optical front end provides discriminative features, allowing VMVP to adapt to different classification tasks by training a compact electronic readout without re-optimizing the optical hardware.

Figure~\ref{fig3}f compares VMVP with digital neural networks in terms of electronic operations, inference latency, energy consumption, and MNIST classification accuracy. At comparable classification accuracy, VMVP requires 97.7\% fewer electronic operations than a CNN comprising one convolutional layer and one fully connected layer and 99.57\% fewer than the modified LeNet. The multilayer perceptron with two hidden layers (MLP-2H) achieves 91.75\% accuracy while requiring 160 times as many electronic operations as VMVP. During inference on the CPU, the VMVP electronic backend processes each image in 0.06 ms and consumes 1.45 mJ. Compared with the CNN, the VMVP backend reduces CPU inference latency by a factor of approximately 3.7 and CPU energy consumption by a factor of approximately 5.8. Compared with the modified LeNet, the reduction factors are approximately 7.2 for latency and 12.2 for energy consumption. A fully digital implementation of the VMVP processing pipeline takes 74.26 ms and consumes 3.24 J per image. Offloading feature extraction to the metasurface therefore reduces both inference latency and energy consumption by approximately $1{,}237\times$ and $2{,}234\times$, respectively. Parallel optical convolution in VMVP extracts discriminative spatial features before photodetection, reducing the electronic computational burden and inference costs. Details of the FLOP calculations for digital neural networks are provided in Supplementary Note 14. 

\subsection{Video-based action recognition with VMVP}

\begin{figure*}[tp]
\centering
\includegraphics[width=\textwidth]{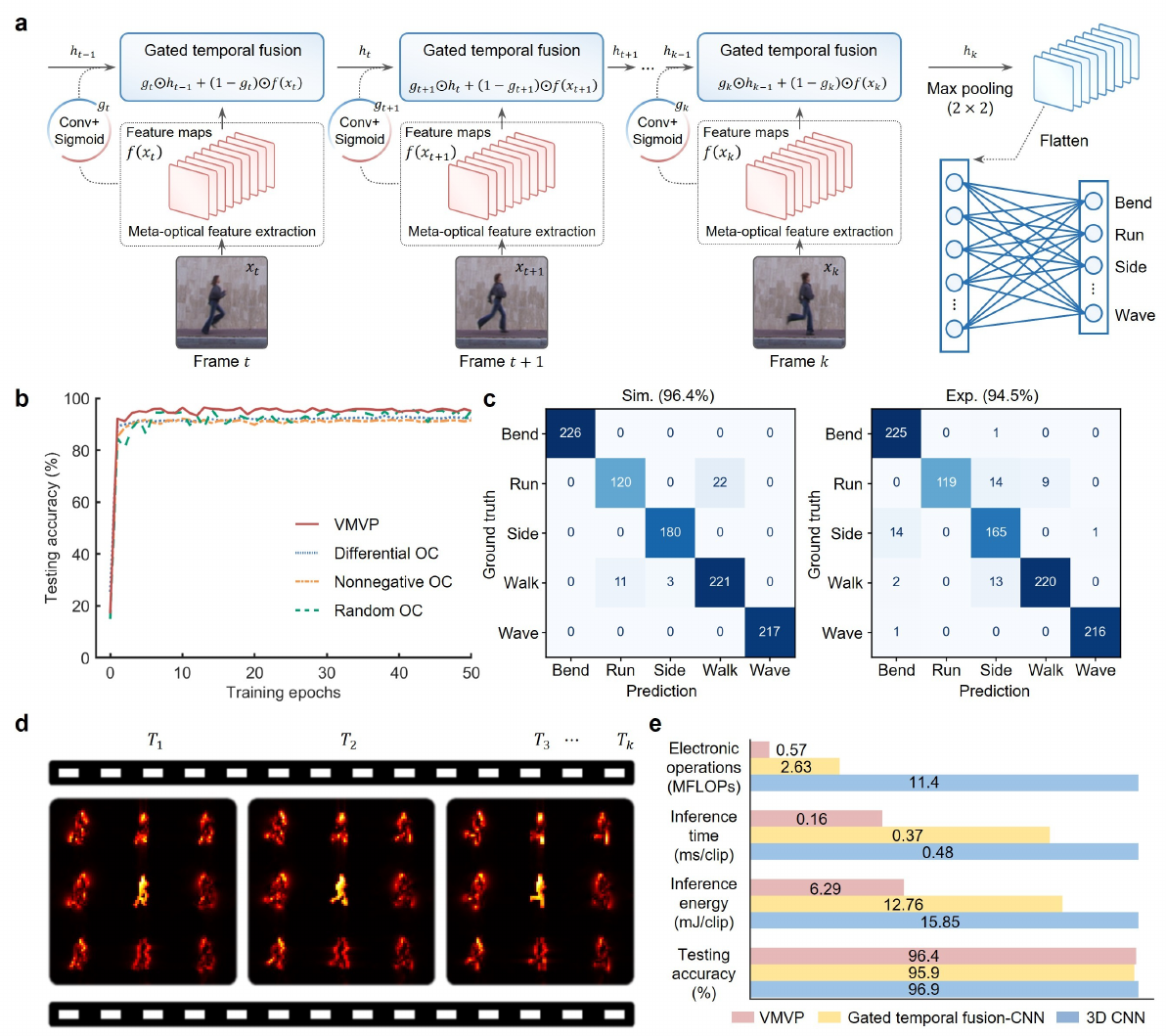}
\caption{\textbf{Human action recognition with VMVP.} \textbf{a}, Schematic workflow of VMVP for video-based human action recognition. \textbf{b}, Classification accuracy on $1{,}000$ test clips from the Weizmann dataset as a function of training epoch for VMVP, differential OC, nonnegative OC and random OC. \textbf{c}, The simulated and experimental confusion matrices of action prediction results evaluated on $1{,}000$ test sequences of the Weizmann dataset. \textbf{d}, Representative optically extracted feature maps from temporally sampled frames of a `run’ sequence. \textbf{e}, Comparison of VMVP with gated temporal fusion-CNN and 3D CNN in terms of electronic operations, inference time, inference energy consumption, and classification accuracy.}
\label{fig4} 
\end{figure*}

Beyond static-image classification, VMVP enables high-accuracy human action recognition from video sequences. To demonstrate this capability, we develop a recurrent neural network (RNN)-inspired architecture, as illustrated in Figure~\ref{fig4}a. The meta-optical front end processes each input frame to generate multiple feature maps in parallel. The sensor-recorded features are then integrated with the preceding hidden state through gated temporal fusion to update the temporal representation. After all frames are processed, the final hidden state is passed through max-pooling and one FC layer to produce class probabilities. The constructed architecture is evaluated on five action classes from the Weizmann dataset~\mbox{\cite{56}}, namely bend, run, side, walk, and wave, using three-frame sequences (Supplementary Video 3). 

To evaluate the effectiveness of optical feature extraction for human action recognition, we compare VMVP with differential, nonnegative, and random optical convolution while keeping the temporal fusion and classification architecture unchanged. Figure~\ref{fig4}b shows the test accuracy as a function of training epoch on $1{,}000$ test clips from the Weizmann dataset. VMVP exhibits more stable convergence and achieves higher recognition accuracy than the other methods evaluated, demonstrating the effectiveness of optical front-end processing with task-agnostic feature extraction. As shown by the confusion matrices in Figure~\ref{fig4}c, VMVP achieves action recognition accuracies of 96.4\% in simulation and 94.5\% experimentally. Representative frames of the `run' action from the Weizmann dataset and the corresponding feature maps are shown in Figure~\ref{fig4}d. The metasurface emphasizes action-relevant spatial features, including body contours, orientations, and postures. These compact frame-level representations facilitate subsequent temporal fusion and enable action recognition with a lightweight electronic model containing 8.9K digital parameters. 

Figure~\ref{fig4}e compares VMVP with a gated temporal fusion-CNN and a 3D CNN in terms of electronic operations, inference latency, inference energy consumption, and action recognition accuracy. The gated temporal fusion-CNN applies a shared digital convolutional layer to each input frame, requiring 2.63 MFLOPs per clip and achieving an accuracy of 95.9\%. By performing feature extraction in the optical domain, VMVP achieves 96.4\% accuracy at 0.57 MFLOPs per clip, requiring 78.3\% fewer electronic operations than the gated temporal fusion-CNN. At comparable accuracy, VMVP requires 95.0\% fewer electronic operations than the 3D CNN, which uses 11.4 MFLOPs per clip. For electronic inference on the CPU, the VMVP electronic backend processes each clip in 0.16 ms and consumes 6.29 mJ. Relative to the gated temporal fusion-CNN, VMVP reduces inference latency by a factor of 2.3 and energy consumption by a factor of 2. Relative to the 3D CNN, the reduction factors are 3 for latency and 2.5 for energy consumption. A fully digital implementation of the VMVP processing pipeline on the CPU takes 202.56~ms and consumes 8.71 J per clip. Shifting feature extraction to the metasurface therefore reduces both inference latency and energy consumption by approximately $1{,}266\times$ and $1{,}385\times$, respectively. By combining hardware-level convolutional processing with lightweight electronic temporal fusion, VMVP enables accurate action recognition while substantially reducing the inference latency and energy consumption.

\subsection{Noise-robust imaging with VMVP}

\begin{figure*}[tp]
\centering
\includegraphics[width=0.94\textwidth]{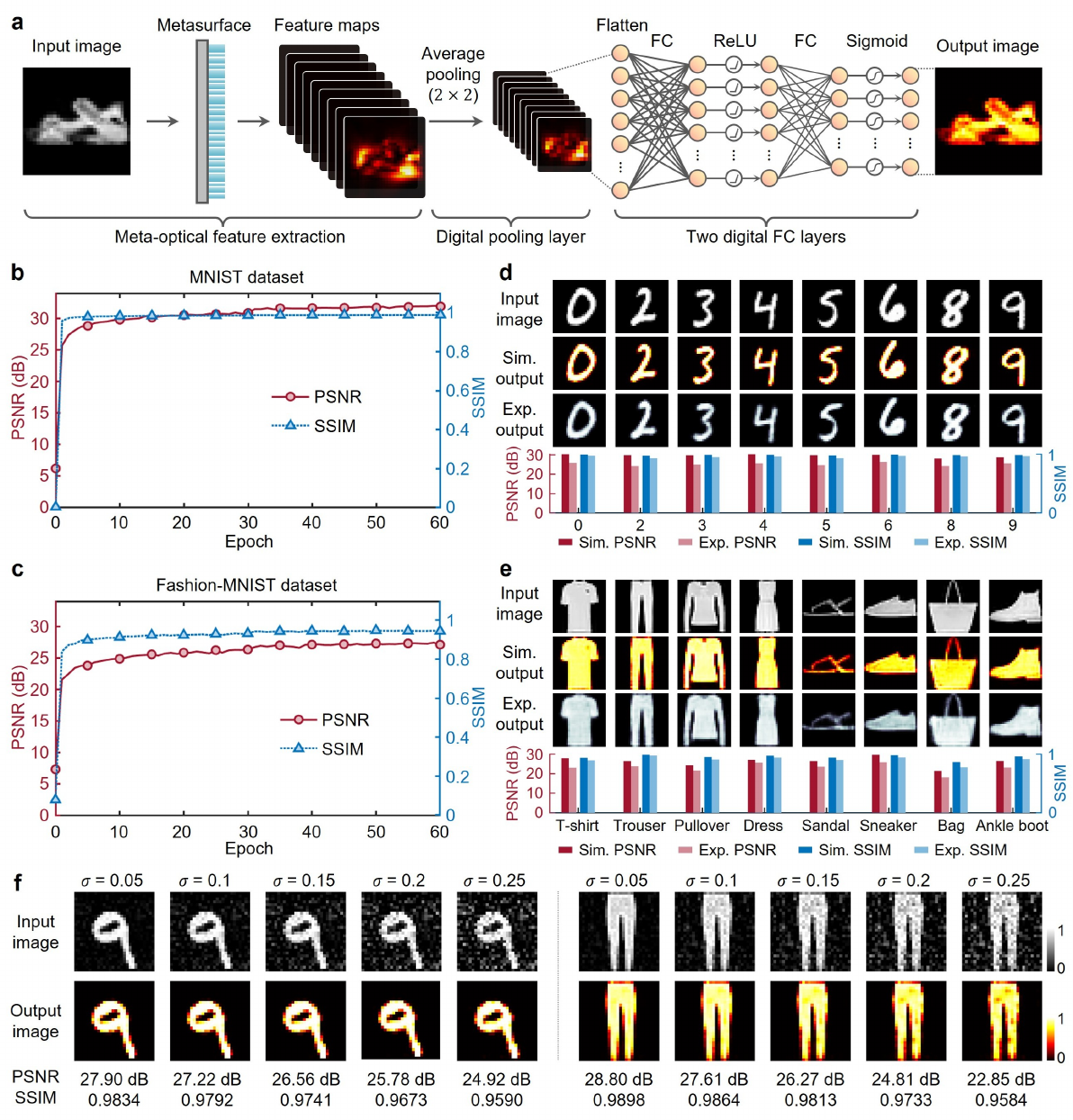}
\caption{\textbf{Noise-robust imaging with VMVP on the MNIST and Fashion-MNIST datasets.} \textbf{a}, Schematic illustration of the VMVP-based imaging framework. \textbf{b},\textbf{c}, Average PSNR and SSIM evaluated over 200 test samples from the MNIST (\textbf{b}) and Fashion-MNIST (\textbf{c}) datasets as a function of training epoch. \textbf{d},\textbf{e}, Comparison between simulated and experimental images for the MNIST (\textbf{d}) and Fashion-MNIST (\textbf{e}) datasets. Corresponding PSNR and SSIM values are shown below each image for both simulation and experiment. \textbf{f}, Representative input targets and their corresponding outputs under different noise standard deviations, with the corresponding PSNR and SSIM values shown below each result.}
\label{fig5} 
\end{figure*}

Beyond target classification and video-based action recognition, VMVP also enables noise-robust imaging. The realization of noise-robust imaging from noise-corrupted targets with high speed and low power consumption is essential for emerging applications such as autonomous driving, real-time biomedical diagnostics, and machine vision~\mbox{\cite{51}}. Conventional frameworks typically rely on large-scale digital neural networks comprising multiple convolutional and FC layers~\mbox{\cite{52}}. The extensive computation required by these electronic architectures introduces substantial latency and energy overheads, limiting their deployment in edge vision systems. To address this challenge, we develop VMVP that combines a meta-optical front end for feature extraction with a lightweight electronic neural network for image reconstruction. The workflow of the VMVP-based imaging framework is illustrated in Figure~\ref{fig5}a. The input object field is encoded by the metasurface into nine distinct feature maps that are acquired simultaneously in a single shot. After $2 \times 2 $ average pooling, the compressed feature maps are fed to a two-layer FC network with ReLU and sigmoid activations to obtain high-quality images.

To quantitatively characterize the evolution of imaging performance during training, we plot the mean peak signal-to-noise ratio (PSNR) and structural similarity index measure (SSIM) as functions of training epoch for MNIST and Fashion-MNIST in Figures~\ref{fig5}b and~\ref{fig5}c, respectively. The metrics are evaluated using 200 test images from each of the MNIST and Fashion-MNIST datasets. Specifically, the average PSNR and SSIM achieved on the MNIST dataset are $31.99$ dB and $0.9889$, respectively, while those for the Fashion-MNIST dataset are $27.27$ dB and $0.9450$. Representative input targets and their simulated and experimental outputs are presented in Figures~\ref{fig5}d and \ref{fig5}e. The proposed VMVP enables high-fidelity imaging of both simple handwritten digits from the MNIST dataset and structurally complex fashion items from the Fashion-MNIST dataset. Notably, the experimental outputs show close agreement with the simulations, as confirmed by the high PSNR and SSIM values shown below each image. 

To validate the noise-robust imaging of VMVP, we introduce additive white Gaussian noise with varying standard deviations into the test objects, whereas the model is trained on noise-free objects. Figure~\ref{fig5}f presents representative imaging results on the MNIST and Fashion-MNIST datasets under different noise standard deviations. As the noise level increases, VMVP effectively suppresses noise-induced artifacts while preserving the structural information and visual fidelity of objects. Quantitative evaluations based on PSNR and SSIM metrics, presented below each result, further validate the robust imaging performance of VMVP across diverse noise conditions. Even under severe noise perturbations with a standard deviation of $\sigma = 0.25$, VMVP achieves PSNR values of $24.92$ dB and $22.85$ dB for the digit `9' and the `Trouser' image, respectively. A further comparison of imaging performance with and without feature extraction is provided in Supplementary Note 15. The predesigned optical encoding helps preserve key spatial features, enabling noise-robust imaging.

\section{Conclusion}

We have developed VMVP, a versatile metasurface vision processor that performs optical convolution using a single passive metasurface. The metasurface spatially multiplexes predesigned complex-amplitude convolution kernels to extract explicit structural features in parallel before photodetection. The captured feature maps are subsequently processed by a lightweight digital neural network, preserving the programmability and flexibility required for diverse vision tasks. Using the same fabricated metasurface, we demonstrate high-accuracy target classification and video-based human action recognition, as well as noise-robust classification and imaging. With a training-free optical front end, VMVP reduces per-epoch training time and energy consumption by more than an order of magnitude relative to task-optimized optical convolution methods. For visual inference, VMVP requires 97.7\% fewer electronic operations for handwritten digit classification and 78.3\% fewer for video-based action recognition than the corresponding digital CNN baselines at comparable accuracy. VMVP achieves an estimated computing speed of 20.69 TOPS and energy efficiency of 4.32 TOPS/W, offering orders-of-magnitude improvements over several representative optoelectronic platforms (as detailed in Supplementary Note 18). 

VMVP shifts a substantial portion of visual processing from electronics-dominated computation to efficient optoelectronic computing, establishing a practical route toward low-latency, energy-efficient vision processing. By integrating multichannel focusing and feature encoding within a single layer of dielectric nanostructures, VMVP offers a compact alternative to bulky optical assemblies for front-end feature extraction. The planar metasurface could facilitate packaging into a compact, deployable vision module for real-time, low-power edge applications. Expanding the kernel set with additional orientations or spatial encodings could provide richer feature representations for more complex visual scenes. Adapting VMVP to more complex scenes could support future applications in edge intelligence and autonomous perception. These results highlight the effectiveness of transferring computationally intensive convolution from digital processors to meta-optical devices, paving the way for energy-efficient visual processing in autonomous driving, wearable devices, and robotics.

\section{Experimental Section}

\subsection{Metasurface fabrication}

The metasurface was fabricated on a 500-$\mu$m-thick silicon dioxide substrate. First, a 600-nm-thick silicon layer was deposited on the substrate by plasma-enhanced chemical vapor deposition (PECVD). Then, a 400-nm-thick layer of polymethyl methacrylate (PMMA) electron-beam resist was spin-coated onto the silicon layer, followed by a layer of AR-PC 5092.02 conductive resist. The desired pattern was subsequently defined by electron-beam lithography (JBX-6300FS, JEOL) at an accelerating voltage of 100~kV with a base dose of 1000 $\mu$C/cm$^{2}$. After exposure, the resist was developed in a methyl isobutyl ketone/isopropyl alcohol (MIBK/IPA) solution for 40 seconds and rinsed with isopropyl alcohol (IPA) for 30 seconds. An 80-nm-thick chromium (Cr) layer was then deposited by electron-beam evaporation to serve as a hard mask for subsequent etching. Lift-off was performed by immersing the sample in acetone at 65 $^\circ$C followed by ultrasonication, leaving the patterned Cr mask on the silicon surface. Finally, the pattern was transferred into the silicon layer by inductively coupled plasma reactive ion etching (ICP-RIE) using hydrogen bromide (HBr) for 170 seconds. The residual Cr was removed using cerium(IV) ammonium nitrate to obtain the metasurface chip shown in Figure~\ref{fig2}b. Notably, four sets of identical patterns were exposed at different electron-beam doses to experimentally determine the optimal pattern. A schematic illustration of the fabrication process is provided in Supplementary Figure 9.

\subsection{Information processing in VMVP}
The complete processing pipeline of VMVP can be expressed as
\begin{equation}
\widehat{u}_o=\mathcal{D}\circ\mathcal{S}\circ\mathcal{N}\circ\mathcal{P}_{d_{2}}\circ\mathcal{M}\circ\mathcal{P}_{d_{1}}\left ( u_{i} \right ),  
\label{eq5}
\end{equation}
where $\circ$ denotes operation composition. $u_i$ is the input target. $\mathcal{P}_{d_{1}}$ and $\mathcal{P}_{d_{2}}$ represent free-space propagation operators,  which are calculated based on the angular spectrum model~\mbox{\cite{53}}. $d_{1}$ is the propagation distance from the input plane to the metasurface, while $d_{2}$ is the propagation distance from the metasurface to the image sensor. $\mathcal{M}$ denotes the metasurface modulation operator, corresponding to an element-wise multiplication with the transmission function $M = A_\textrm{meta} \textrm{exp}(\mathrm{j}\Phi _{\textrm{meta}})$, where $A_\textrm{meta}$ and $\Phi _{\textrm{meta}}$ denote the amplitude and phase profiles of the metasurface, respectively. $\mathcal{P}_{d_{1}}$, $\mathcal{M}$, and $\mathcal{P}_{d_{2}}$ constitute a fully passive linear optical computing process for parallel feature extraction. $\mathcal{N}$ denotes the nonlinear activation through the photoelectric conversion process of the image sensor, where the modulated optical field is transformed into measurable intensity distributions. $\mathcal{S}$ represents pixel integration and spatial sampling by the sensor. Finally, $\mathcal{D}$ denotes the electronic post-processing operator. $\widehat{u}_o$ is the final inference output for vision tasks. The longitudinal intensity distributions of the optical field after modulation by the metasurface are shown in Supplementary Note 16.

\subsection{Computing performance of VMVP}

Detailed calculation procedures for evaluating the computing performance of VMVP are provided in Supplementary Note 17. Since the majority of computational operations are performed in the optical domain, VMVP offers advantages in computing speed and energy efficiency. The computing speed of VMVP, defined as the total number of operations performed per second, reaches 20.69 TOPS for the classification task. With pre-detection feature extraction implemented using a passive metasurface, the energy efficiency of VMVP is estimated based on the total number of computational operations and the corresponding power consumption of the laser source, image sensor, and electronic processor. VMVP achieves an energy efficiency of up to 4.32 TOPS/W, corresponding to approximately 455 times that of the Intel 12th-Gen i9-12900 CPU (9.5 GOPS/W)~\mbox{\cite{54}} and 43 times that of the NVIDIA V100 graphics processing unit (GPU, 100 GOPS/W)~\mbox{\cite{55}}. A detailed comparison of the performance of VMVP with that of other optoelectronic computing architectures is provided in Supplementary Note 18.

\subsection{Data preprocessing and training details}

The benchmark MNIST handwritten digit dataset and Fashion-MNIST dataset were employed to demonstrate visual processing tasks, including target classification and noise-robust imaging. Both datasets contain 10 classes, with $20{,}000$ images used for training. The test datasets comprised unseen images that were excluded from the training process, enabling an objective evaluation of model performance. The MNIST dataset contains digit categories from 0 to 9, while the Fashion-MNIST dataset contains product types of T-shirt, trousers, pullover, dress, coat, sandal, shirt, sneaker, bag and ankle boot. For the human action recognition demonstration, we constructed a five-class subset of the Weizmann dataset comprising bend, run, side, walk, and wave. The subset contained 45 video sequences from nine subjects, with each subject performing each action. The binary human silhouette mask accompanying each frame was used as input to VMVP. For subject-independent evaluation, 30 video sequences from six subjects were used for training, whereas 15 sequences from the remaining three subjects were reserved exclusively for testing. Each video sequence was segmented into three-frame subsequences using a sliding temporal window, with the frames in each subsequence sampled at two-frame intervals. After data augmentation, the Weizmann training and test sets contained $3{,}552$ and $1{,}000$ subsequences, respectively. 

The proposed VMVP combines meta-optical feature extraction with lightweight electronic neural networks for task inference. Through spatial multiplexing, the metasurface incorporating vortex-phase and $\pi$-phase-step modulations simultaneously encodes multichannel visual features of input targets in a single shot, thereby functioning as a training-free optical analogue of a convolutional layer in CNNs. All electronic networks were optimized using the adaptive moment estimation (Adam) optimizer with task-specific loss functions and learning-rate schedules. To reduce the discrepancy between numerical simulations and the experimental optical system, the networks were first pre-trained in silico and subsequently fine-tuned using experimentally measured data. The fine-tuning procedure accounted for deviations in the measured optical features arising from metasurface fabrication tolerances, optical misalignment, and detector noise. Model training and testing were performed on a computing platform equipped with an Intel Core i7-14650HX processor.

For target classification, the optically generated feature maps were processed by a shallow digital network. The network was trained by minimizing the cross-entropy loss, with an initial learning rate of 0.002 that was multiplied by 0.5 every 20 epochs. For video-based action recognition, the electronic backend incorporated a gated temporal fusion module to integrate frame-wise features across successive time steps, followed by max pooling and a fully connected layer for action prediction. The network parameters were trained using the cross-entropy loss with an initial learning rate of 0.005, which was multiplied by 0.5 every 20 epochs. For noise-robust imaging, a lightweight decoder comprising two fully connected layers was used. The decoder was trained using a composite objective combining the mean squared error and structural similarity losses, with an initial learning rate of 0.001 that was multiplied by 0.5 every 30 epochs.

\subsection{Action recognition and evaluation}

The RNN-inspired architecture for video-based action recognition is illustrated in Figure~\ref{fig4}a. Given an input video sequence, each frame is processed sequentially by meta-optical feature extraction to obtain multichannel feature maps. The extracted feature maps acquired at different time steps are progressively integrated through a gated temporal fusion mechanism. Specifically, the optical feature maps of the first frame are used to initialize the hidden state. At each subsequent time step $t$, the preceding hidden state $h_{t-1}$ is concatenated with the feature maps of the current frame $f(x_t)$ along the channel dimension. The concatenated results are passed through a $1\times1$ convolutional layer with parameters shared across time steps, followed by a sigmoid activation to generate the gating map $g_{t}$. The gating map adaptively balances the contributions of the accumulated temporal information and the current-frame features. Accordingly, the hidden state $h_{t}$ is updated as 
\begin{equation}
h_{t}=g_{t} \odot h_{t-1}+\left(1-g_{t}\right) \odot f\left(x_{t}\right),
\label{eq6}
\end{equation}
where $\odot$ denotes element-wise multiplication, and $f(\cdot)$ represents the feature-mapping function implemented by the metasurface. The sigmoid activation constrains each element of $g_{t}$ to the interval $(0,1)$.  After the final time step $k$, the final hidden state $h_{k}$ is mapped to class scores to predict the action category. The recurrent hidden-state update enables the architecture to process variable-length input sequences. Action recognition performance was evaluated using test sequences from subjects excluded from model training. Each test sample comprised three temporally sampled frames associated with a corresponding action label. Recognition accuracy was calculated as the proportion of test samples for which the predicted action label matched the ground-truth label.

\subsection{Evaluation criteria for noise-robust imaging}
The imaging performance of VMVP is quantitatively evaluated using the PSNR and SSIM. PSNR characterizes the pixel-level fidelity of the output image $\hat{x}$ relative to the corresponding ground-truth image $x$ and is defined as

\begin{equation}
\textrm{PSNR}=10\log_{10}(\frac{\textrm{MAX}^2}{\textrm{MSE}} ),  
\label{eq7}
\end{equation}
where $\mathrm{MAX}$ denotes the maximum pixel intensity value. $\mathrm{MSE}$ represents the mean squared error, which can be expressed as
\begin{equation}
\textrm{MSE}=\frac{1}{M}\sum_{m=1}^{M}\left | \hat x_{m} - x_{m} \right |^{2},
\label{eq8}
\end{equation}
where $M$ denotes the total number of pixels in the output image. Higher PSNR values correspond to enhanced fidelity and reduced distortion.

To further assess perceptual quality and structural consistency, SSIM, which jointly considers luminance similarity, contrast consistency, and structural correspondence between images, is employed and calculated as
\begin{equation}
{\rm{SSIM}}\left( {\hat x,x} \right) = \frac{{\left( {2{\mu _{\hat x}}{\mu _x} + {c_1}} \right)\left( {2{\sigma _{\hat{x}x}} + {c_2}} \right)}}{{\left( {\mu _{\hat x}^2 + \mu {}_x^2 + {c_1}} \right)\left( {\sigma _{\hat x}^2 + \sigma_x^2 + {c_2}} \right)}},  
\label{eq9}
\end{equation}
where $\mu$, $\sigma$, and $\sigma_{\hat{x}x}$ denote the local mean intensity, standard deviation, and cross-covariance of the predicted and ground-truth images, respectively. $c_{1}$ and $c_{2}$ are constants introduced to stabilize the division operation. SSIM values approaching unity reflect high structural fidelity and perceptual similarity to the ground-truth image.


\begin{thebibliography}{64}

\bibitem{1}
D.~N. Neshev and A.~E. Miroshnichenko.
\newblock ``Enabling smart vision with metasurfaces.''  {\it Nature
  Photonics\/}~17, no. 1 (2023): 26--35.

\bibitem{2}
S.~Feng, H.~Zhu, H.~Sun, et~al.
\newblock ``Breaking through safety performance stagnation in autonomous
  vehicles with dense learning.''  {\it Nature Communications\/}~17, no. 1
  (2026): 3163.

\bibitem{3}
Y.~Gao, D.~Wu, J.~Song, et~al.
\newblock ``A wearable obstacle avoidance device for visually impaired
  individuals with cross-modal learning.''  {\it Nature Communications\/}~16,
  no. 1 (2025): 2857.

\bibitem{4}
D.~Ou, J.~J. Hagenaars, M.~R. Jankowski, et~al.
\newblock ``Efficient robot navigation inspired by honeybee learning flights.''
   {\it Nature\/}~653 (2026): 1039--1046.

\bibitem{5}
Y.~LeCun, Y.~Bengio, and G.~Hinton.
\newblock ``Deep learning.''  {\it Nature\/}~521, no. 7553 (2015): 436--444.

\bibitem{6}
A.~Mehonic and A.~J. Kenyon.
\newblock ``Brain-inspired computing needs a master plan.''  {\it
  Nature\/}~604, no. 7905 (2022): 255--260.

\bibitem{69}
Q.~Ren, C.~Zhu, S.~Ma, et~al.
\newblock ``Optoelectronic devices for in-sensor computing.''  {\it Advanced
  Materials\/}~37, no. 23 (2025): 2407476.

\bibitem{70}
H.~Shao, W.~Wang, Y.~Zhang, et~al.
\newblock ``Adaptive in-sensor computing for enhanced feature perception and
  broadband image restoration.''  {\it Advanced Materials\/}~37, no. 6 (2025):
  2414261.

\bibitem{72}
M.~Kumar, H.~Park, and H.~Seo.
\newblock ``A single-pixel event photoactive device for real-time, in-sensor
  spatiotemporal optical information processing.''  {\it Advanced
  Materials\/}~37, no. 1 (2025): 2406607.

\bibitem{75}
L.~Shan, C.~Xu, J.~Pan, et~al.
\newblock ``A simple optical convolution strategy based on versatile adjustable
  optical convolution kernel for all-optical convolution computing.''  {\it
  Advanced Materials\/}~37, no. 27 (2025): 2420534.

\bibitem{10}
P.~L. McMahon.
\newblock ``The physics of optical computing.''  {\it Nature Reviews
  Physics\/}~5, no. 12 (2023): 717--734.

\bibitem{11}
G.~Wetzstein, A.~Ozcan, S.~Gigan, et~al.
\newblock ``Inference in artificial intelligence with deep optics and
  photonics.''  {\it Nature\/}~588, no. 7836 (2020): 39--47.

\bibitem{31}
T.~Badloe, S.~Lee, and J.~Rho.
\newblock ``Computation at the speed of light: metamaterials for all-optical
  calculations and neural networks.''  {\it Advanced Photonics\/}~4, no. 6
  (2022): 064002.

\bibitem{33}
N.~Wu, Y.~Sun, J.~Hu, et~al.
\newblock ``Intelligent nanophotonics: when machine learning sheds light.''
  {\it eLight\/}~5, no. 1 (2025): 5.

\bibitem{62}
C.~Wang, Y.~Cheng, Z.~Xu, Q.~Dai, and L.~Fang.
\newblock ``Diffractive tensorized unit for million-TOPS general-purpose
  computing.''  {\it Nature Photonics\/}~19, no. 10 (2025): 1078--1087.

\bibitem{63}
Z.~Chen, A.~Sludds, R.~Davis~III, et~al.
\newblock ``Deep learning with coherent VCSEL neural networks.''  {\it Nature
  Photonics\/}~17, no. 8 (2023): 723--730.

\bibitem{12}
J.~Hu, D.~Mengu, D.~C. Tzarouchis, B.~Edwards, N.~Engheta, and A.~Ozcan.
\newblock ``Diffractive optical computing in free space.''  {\it Nature
  Communications\/}~15, no. 1 (2024): 1525.

\bibitem{13}
D.~Xu, Y.~Ma, G.~Jin, and L.~Cao.
\newblock ``Intelligent photonics: a disruptive technology to shape the present
  and redefine the future.''  {\it Engineering\/}~46 (2025): 186--213.

\bibitem{14}
Y.~Ma, Z.~Wang, J.~An, et~al.
\newblock ``Diffractive optical neural networks for intelligent informatics:
  image processing, communications, and quantum applications.''  {\it Advanced
  Photonics\/}~8, no. 5 (2026): 054001.

\bibitem{67}
Y.~Lv, Y.~Wei, S.~Zhu, J.~Hu, M.~Gu, and Y.~Zhang.
\newblock ``Femtosecond laser-induced refractive index modulation of 2D
  perovskites for phase-modulated holographic neural networks.''  {\it ACS
  Photonics\/}~12, no. 7 (2025): 3618--3625.

\bibitem{15}
X.~Lin, Y.~Rivenson, N.~T. Yardimci, et~al.
\newblock ``All-optical machine learning using diffractive deep neural
  networks.''  {\it Science\/}~361, no. 6406 (2018): 1004--1008.

\bibitem{16}
Y.~Chen, X.~Sun, L.~Tan, et~al.
\newblock ``All-optical synthesis chip for large-scale intelligent semantic
  vision generation.''  {\it Science\/}~390, no. 6779 (2025): 1259--1265.

\bibitem{23}
H.~Yu, Z.~Huang, S.~Lamon, et~al.
\newblock ``All-optical image transportation through a multimode fibre using a
  miniaturized diffractive neural network on the distal facet.''  {\it Nature
  Photonics\/}~19 (2025): 486--493.

\bibitem{34}
C.~He, X.~Li, H.~Wang, et~al.
\newblock ``Orbital angular momentum multiplexing diffractive neural networks
  for high-capacity optical inference.''  {\it Nature Photonics\/}~20 (2026):
  896--904.

\bibitem{17}
Y.~Chen, M.~Nazhamaiti, H.~Xu, et~al.
\newblock ``All-analog photoelectronic chip for high-speed vision tasks.''
  {\it Nature\/}~623, no. 7985 (2023): 48--57.

\bibitem{19}
T.~Zhou, X.~Lin, J.~Wu, et~al.
\newblock ``Large-scale neuromorphic optoelectronic computing with a
  reconfigurable diffractive processing unit.''  {\it Nature Photonics\/}~15,
  no. 5 (2021): 367--373.

\bibitem{20}
A.~Song, S.~N. Murty~Kottapalli, R.~Goyal, B.~Sch{\"o}lkopf, and P.~Fischer.
\newblock ``Low-power scalable multilayer optoelectronic neural networks
  enabled with incoherent light.''  {\it Nature Communications\/}~15, no. 1
  (2024): 10692.

\bibitem{22}
T.~Wang, M.~M. Sohoni, L.~G. Wright, et~al.
\newblock ``Image sensing with multilayer nonlinear optical neural networks.''
  {\it Nature Photonics\/}~17, no. 5 (2023): 408--415.

\bibitem{25}
J.~Ye, T.~Wu, A.~Bazammul, et~al.
\newblock ``Orbital angular momentum beams demultiplexing using a hybrid
  {Fourier} phase shift neural network.''  {\it Photonics Research\/}~13, no.
  12 (2025): B120--B132.

\bibitem{61}
S.~Zhang, X.~Jiang, B.~Wu, et~al.
\newblock ``Photonic edge intelligence chip for multi-modal sensing, inference
  and learning.''  {\it Nature Communications\/}~16, no. 1 (2025): 10136.

\bibitem{26}
J.~Chang, V.~Sitzmann, X.~Dun, W.~Heidrich, and G.~Wetzstein.
\newblock ``Hybrid optical-electronic convolutional neural networks with
  optimized diffractive optics for image classification.''  {\it Scientific
  Reports\/}~8, no. 1 (2018): 12324.

\bibitem{27}
M.~Miscuglio, Z.~Hu, S.~Li, et~al.
\newblock ``Massively parallel amplitude-only {Fourier} neural network.''  {\it
  Optica\/}~7, no. 12 (2020): 1812--1819.

\bibitem{29}
Y.~Zhang, Q.~Zhang, H.~Yu, Y.~Zhang, H.~Luan, and M.~Gu.
\newblock ``Memory-less scattering imaging with ultrafast convolutional optical
  neural networks.''  {\it Science Advances\/}~10, no. 24 (2024): eadn2205.

\bibitem{21}
Z.~Huang, W.~Shi, S.~Wu, Y.~Wang, S.~Yang, and H.~Chen.
\newblock ``Pre-sensor computing with compact multilayer optical neural
  network.''  {\it Science Advances\/}~10, no. 30 (2024): eado8516.

\bibitem{28}
W.~Shi, Z.~Huang, H.~Huang, et~al.
\newblock ``{LOEN}: lensless opto-electronic neural network empowered machine
  vision.''  {\it Light: Science \& Applications\/}~11, no. 1 (2022): 121.

\bibitem{32}
Y.~Hu, H.~Chi, and H.~Duan.
\newblock ``Metaoptics merging computational optics and optical computing
  toward intelligent visual perception.''  {\it Science Advances\/}~12, no. 1
  (2026): eaea8941.

\bibitem{76}
X.~Zang, Z.~Tan, Z.~Gao, et~al.
\newblock ``Nonorthogonal polarization-multiplexed and detachable diffractive
  processors.''  {\it Advanced Materials\/}~38, no. 58 (2026): e74700.

\bibitem{77}
F.~Zhang, M.~Pu, X.~Li, et~al.
\newblock ``Extreme-angle silicon infrared optics enabled by streamlined
  surfaces.''  {\it Advanced Materials\/}~33, no. 11 (2021): 2008157.

\bibitem{44}
N.~Yu, P.~Genevet, M.~A. Kats, et~al.
\newblock ``Light propagation with phase discontinuities: generalized laws of
  reflection and refraction.''  {\it Science\/}~334, no. 6054 (2011): 333--337.

\bibitem{73}
Y.~Yin, Q.~Jiang, H.~Wang, et~al.
\newblock ``Multi-dimensional multiplexed metasurface holography by inverse
  design.''  {\it Advanced Materials\/}~36, no. 21 (2024): 2312303.

\bibitem{74}
L.~Huang, H.~M{\"u}hlenbernd, X.~Li, et~al.
\newblock ``Broadband hybrid holographic multiplexing with geometric
  metasurfaces.''  {\it Advanced Materials\/}~27, no. 41 (2015): 6444--6449.

\bibitem{64}
X.~Liang, Z.~Zhou, Z.~Li, et~al.
\newblock ``All-optical multiplexed meta-differentiator for tri-mode surface
  morphology observation.''  {\it Advanced Materials\/}~35, no. 29 (2023):
  2301505.

\bibitem{35}
H.~Zheng, Q.~Liu, I.~I. Kravchenko, X.~Zhang, Y.~Huo, and J.~G. Valentine.
\newblock ``Multichannel meta-imagers for accelerating machine vision.''  {\it
  Nature Nanotechnology\/}~19, no. 4 (2024): 471--478.

\bibitem{36}
H.~Zheng, Q.~Liu, Y.~Zhou, I.~I. Kravchenko, Y.~Huo, and J.~Valentine.
\newblock ``Meta-optic accelerators for object classifiers.''  {\it Science
  Advances\/}~8, no. 30 (2022): eabo6410.

\bibitem{37}
K.~Wei, X.~Li, J.~Froech, et~al.
\newblock ``Spatially varying nanophotonic neural networks.''  {\it Science
  Advances\/}~10, no. 45 (2024): eadp0391.

\bibitem{38}
M.~Choi, J.~Xiang, A.~Wirth-Singh, S.-H. Baek, E.~Shlizerman, and A.~Majumdar.
\newblock ``Transferable polychromatic optical encoder for neural networks.''
  {\it Nature Communications\/}~16, no. 1 (2025): 5623.

\bibitem{39}
J.~Peng, M.~Luo, Y.~Han, et~al.
\newblock ``Optical metasurfaces for general vision processing on the edge.''
  {\it Nature\/}~654, no. 8120 (2026): 917--925.

\bibitem{68}
D.~Pi, L.~Gao, Y.~Ye, et~al.
\newblock ``Direct laser writing 3D carbon dot array for orbital angular
  momentum holographic encryption.''  {\it Laser \& Photonics Reviews\/}~20,
  no. 1 (2026): e01648.

\bibitem{46}
S.~Han, J.~Pool, J.~Tran, and W.~Dally.
\newblock ``Learning both weights and connections for efficient neural
  network.''  {\it Advances in Neural Information Processing Systems\/}~28
  (2015): 1135--1143.

\bibitem{41}
W.~Fu, D.~Zhao, Z.~Li, S.~Liu, C.~Tian, and K.~Huang.
\newblock ``Ultracompact meta-imagers for arbitrary all-optical convolution.''
  {\it Light: Science \& Applications\/}~11, no. 1 (2022): 62.

\bibitem{42}
X.~Qiu, J.~Zhang, Y.~Fan, J.~Zhou, L.~Chen, and D.~P. Tsai.
\newblock ``Metasurface enabled high-order differentiator.''  {\it Nature
  Communications\/}~16, no. 1 (2025): 2437.

\bibitem{43}
X.~Fang, X.~Hu, B.~Li, et~al.
\newblock ``Orbital angular momentum-mediated machine learning for
  high-accuracy mode-feature encoding.''  {\it Light: Science \&
  Applications\/}~13, no. 1 (2024): 49.

\bibitem{45}
H.~Ren, X.~Li, and M.~Gu.
\newblock ``Polarization-multiplexed multifocal arrays by a
  $\pi$-phase-step-modulated azimuthally polarized beam.''  {\it Optics
  Letters\/}~39, no. 24 (2014): 6771--6774.

\bibitem{47}
R.~Lin, J.~Zhou, C.~Chen, and D.~P. Tsai.
\newblock ``Challenges and opportunities of metalenses.''  {\it Nature Reviews
  Electrical Engineering\/}~3 (2026): 214--225.

\bibitem{65}
M.~Q. Mehmood, S.~Mei, S.~Hussain, et~al.
\newblock ``Visible-frequency metasurface for structuring and spatially
  multiplexing optical vortices.''  {\it Advanced Materials\/}~28, no. 13
  (2016): 2533--2539.

\bibitem{66}
H.~Ahmed, Y.~Intaravanne, Y.~Ming, et~al.
\newblock ``Multichannel superposition of grafted perfect vortex beams.''  {\it
  Advanced Materials\/}~34, no. 30 (2022): 2203044.

\bibitem{49}
Y.~LeCun, L.~Bottou, Y.~Bengio, and P.~Haffner.
\newblock ``Gradient-based learning applied to document recognition.''  {\it
  Proceedings of the IEEE\/}~86, no. 11 (1998): 2278--2324.

\bibitem{50}
L.~McInnes, J.~Healy, and J.~Melville.
\newblock ``{UMAP}: uniform manifold approximation and projection for dimension
  reduction.''  {\it arXiv preprint arXiv:1802.03426\/} (2018).

\bibitem{56}
L.~Gorelick, M.~Blank, E.~Shechtman, M.~Irani, and R.~Basri.
\newblock ``Actions as space-time shapes.''  {\it IEEE Transactions on Pattern
  Analysis and Machine Intelligence\/}~29, no. 12 (2007): 2247--2253.

\bibitem{51}
{\c{C}}.~I{\c{s}}{\i}l, T.~Gan, F.~O. Ardic, et~al.
\newblock ``All-optical image denoising using a diffractive visual processor.''
   {\it Light: Science \& Applications\/}~13, no. 1 (2024): 43.

\bibitem{52}
A.~E. Ilesanmi and T.~O. Ilesanmi.
\newblock ``Methods for image denoising using convolutional neural network: a
  review.''  {\it Complex \& Intelligent Systems\/}~7, no. 5 (2021):
  2179--2198.

\bibitem{53}
K.~Matsushima and T.~Shimobaba.
\newblock ``Band-limited angular spectrum method for numerical simulation of
  free-space propagation in far and near fields.''  {\it Optics Express\/}~17,
  no. 22 (2009): 19662--19673.

\bibitem{54}
H.~Zhao, Z.~Liu, J.~Tang, et~al.
\newblock ``Energy-efficient high-fidelity image reconstruction with memristor
  arrays for medical diagnosis.''  {\it Nature Communications\/}~14, no. 1
  (2023): 2276.

\bibitem{55}
P.~Yao, H.~Wu, B.~Gao, et~al.
\newblock ``Fully hardware-implemented memristor convolutional neural
  network.''  {\it Nature\/}~577, no. 7792 (2020): 641--646.

\end{thebibliography}
\end{document}